# Wide-field two-colour magneto-optical microscopy of altermagnetic domains in α-MnTe

Oliver J. Amin[1]✉, Michal Hubert[2], Elisa M. Dawa[1], Ivan Soldatov[3], Jan Dzian[2], Alfred Dal Din[1], Andrew W. Rushforth[1], Richard P. Campion[1], Libor Šmejkal[4,5,6,7], Tomas Jungwirth[1,4], Kevin W. Edmonds[1], Rudolf Schäfer[3], Dominik Kriegner[4], Martin Veis[2], Peter Wadley[1]

[1] School of Physics and Astronomy, University of Nottingham, Nottingham, UK
[2] Faculty of Mathematics and Physics, Charles University, Prague, Czech Republic
[3] Leibniz Institute for Solid State and Materials Research (IFW) Dresden, Dresden, Germany
[4] Institute of Physics, Czech Academy of Sciences, Prague, Czech Republic
[5] Max Planck Institute for the Physics of Complex Systems, Dresden, Germany
[6] Max Planck Institute for Chemical Physics of Solids, Dresden, Germany
[7] Institute of Physics, Johannes Gutenberg University Mainz, Mainz, Germany

✉oliver.amin@nottingham.ac.uk

## Abstract

Altermagnets combine compensated magnetic order with time-reversal-symmetry breaking of the electronic structure, enabling electrical and optical responses typically associated with ferromagnets despite vanishing net magnetisation. Resolving their real-space magnetic ordering is essential for developing altermagnetic materials for scalable spintronic technologies. Recent advances in magneto-optical microscopy have opened an accessible route to imaging altermagnetic domains in laboratory setups. However, the slow point-by-point scanning of existing techniques limits single-shot capture of extended magnetic configurations. Here, we demonstrate a symmetry-resolved wide-field optical microscopy technique to image orientational and time-reversed domains in thin-film α-MnTe. Tuning illumination to opposite-sign extrema of the polar magneto-optical spectrum yields differential contrast snapshots of microscopic altermagnetic states across a wide field of view. In lithographic gratings that constrain the Néel-vector axis, macroscopically uniform regions ($>100 \times 80\ \mu m^2$) are prepared and reversibly switched by thermal cycling in a ±80 mT out-of-plane magnetic field. Separating contributions that are odd and even under time reversal of the magnetic state isolates the Kerr and Voigt components, resolving the sign of the altermagnetic order and the orientation of the Néel vector relative to the light polarisation, respectively. Our results establish a viable platform for high-throughput, multi-state altermagnetic domain imaging, opening a pathway toward real-time characterisation and device-relevant studies.

# Main

In condensed matter, time-reversal ($\mathcal{T}$) symmetry breaking enables the generation of spin-polarised electrical currents that underpins spintronic technologies. Magnetic order intrinsically breaks $\mathcal{T}$ symmetry and forms the basis of read–write mechanisms in conventional ferromagnetic (FM) devices, with information stored and detected in the local orientation of the magnetisation. However, the net magnetic moment imposes fundamental limitations on scalability, stability and operation speed. Conventional antiferromagnetic (AF) materials, with antiparallel magnetic order, have compensated magnetic moment leading to intrinsically fast (terahertz) spin dynamics and robustness to external magnetic fields. Electrical switching and readout have been demonstrated in several AF systems; however, these switching effects remain inefficient due to their relativistic spin-orbit torque origin, and readout of the state is restricted to weak relativistic anisotropic magnetoresistance or non-linear transport responses.[1–7]

Symmetry classifications of collinearly ordered magnetic materials have established altermagnetism as a class distinct from conventional ferromagnetism and antiferromagnetism.[8–10] Altermagnets can host strong non-relativistic spin-polarised current effects in the absence of net magnetisation[11] making them extremely promising candidates for high speed and scalable spintronic technologies.[12,13] $\mathcal{T}$-symmetry breaking of the electronic structure[14–17] also enables effective methods, typically associated with FMs, to probe the altermagnetic order vector,[18] through the anomalous Hall effect (AHE),[14,19,20] x-ray magnetic circular dichroism (XMCD)[21] and magneto-optical Kerr effect (MOKE).[22–24]

Real-space domain configurations have been imaged in prototypical altermagnets, α-MnTe[25–31] and hematite,[32,33] using photoemission electron microscopy (PEEM), scanning magneto-optical microscopy and NV magnetometry. However, these techniques remain experimentally demanding and rely on synchrotron facilities or slow point-by-point probes. Recently, millimetre-scale domains in bulk α-MnTe up to $T_{\mathrm{N}}$ were resolved using laboratory-based scanning Sagnac interferometry at 1550 nm, i.e. below the α-MnTe of ≈1.3eV.[27] However, sub-gap optical probing has produced conflicting interpretations regarding intrinsic[27] versus self-doping activated[29] origins. Meanwhile, a reflection circular dichroism study at 633 nm detected no spontaneous signal in epitaxial α-MnTe films and attributed bulk hysteresis to surface defects.[30] Crucially, first-principles calculations for stoichiometric α-MnTe predict strong resonances in the magneto-optical spectral distribution, which oscillate in sign within a narrow energy region, and with vanishing intrinsic signal in the sub-gap region.[10] Moreover, the time-reversal-odd magneto-optical response is insensitive to the in-plane Néel axis and cannot distinguish altermagnetic domains oriented along $[1\bar{1}00]$, $[01\bar{1}0]$ and $[\bar{1}010]$ directions. If time-reversal odd (Kerr rotation or magnetic circular dichroism) and time-reversal even (Voigt rotation or linear birefringence) magneto-optical contributions can be resolved, these different domain orientations may become distinguishable.[28]

Here, we demonstrate a wide-field optical microscopy for efficient imaging of altermagnetic domains in α-MnTe, using synchronised dual-wavelength (colour-multiplexed) illumination tuned to magneto-optical spectral resonances at 540 nm and 578 nm. Leveraging a polar Kerr rotation of up to 50 mdeg, the opposite-sign response across these two bands converts spectral sign reversal into a high-contrast differential signal while suppressing common-mode variations in illumination, reflectivity and optical throughput. Using arrays of thin-film microstructures that pin the Néel-vector axis, we decouple the coexisting Kerr and Voigt contributions to establish wide-field signatures of both the sign and orientation of the altermagnetic order parameter.

The measurements were performed on a 50 nm thick epilayer of α-MnTe(0001), grown by molecular beam epitaxy on an InP(111)A substrate. The α phase of MnTe has a NiAs-type crystal structure with a Néel temperature, $T_{\mathrm{N}}$, of approximately 300 K. The unit cell, shown in Fig. 1a, contains two Mn atoms forming magnetic sublattices with equal and oppositely aligned moments, $\mathbf{M}_1$ and $\mathbf{M}_2$, which define the Néel vector $\mathbf{L} = \mathbf{M}_1 - \mathbf{M}_2$. Unlike in conventional AFs, the sublattices cannot be transposed by translation or inversion because of the symmetry-lowering octahedral arrangement of Te atoms. Instead, they are connected by non-relativistic spin symmetries of the crystal structure: a two-fold spin-space rotation combined with a non-symmorphic six-fold screw-axis real-space rotation ($[\mathcal{C}_2||\mathcal{C}_6 \mathrm{t}_{1/2}]$), and a two-fold spin-space rotation combined with a c-plane mirror transformation ($[\mathcal{C}_2||\mathcal{M}_{\mathrm{z}}]$). These symmetries generate a $\mathcal{T}$-symmetry-breaking altermagnetic g-wave spin polarisation of the electronic structure.[8,10,19]

Time-reversal-odd responses including AHE, XMCD and MOKE can be described by a Hall vector $\mathbf{h}=(\sigma_{zy}, \sigma_{xz}, \sigma_{yx})$, where $\sigma_{ij}=-\sigma_{ji}$ are the antisymmetric components of the frequency-dependent conductivity tensor.[19–21] In α-MnTe thin films, **L** lies in the *a-b* plane due to strong magnetocrystalline anisotropy.[34] The Hall vector components $\sigma_{zy} = \sigma_{xz} = 0$, and the polar Kerr rotation angle $\theta_K$ is proportional to $\sigma_{yx}$. To lowest order it is given by $\sigma_{yx} \propto \cos3\phi$ for angle $\phi$ between **L** and the $[1\bar{1}00]$ direction in the plane. Thus, reversing **L**, along any of the $\langle 1\bar{1}00 \rangle$ directions, flips the sign of $\theta_K$, allowing it to distinguish states with opposite orientations of the Néel vector. The Voigt rotation angle, $\theta_V$, arises from magnetic linear birefringence and dichroism associated with the anisotropic dielectric response, is even under reversal of **L** and depends on the orientation of **L** relative to the incident linear polarisation **p** (Fig. 1b).[35] Recent studies have demonstrated a large $\theta_V$ in α-MnTe.[24,28] In our measurement geometry, its angular dependence provides a sensitivity to the altermagnetic order in the *a-b* plane which is distinct from the Kerr response.

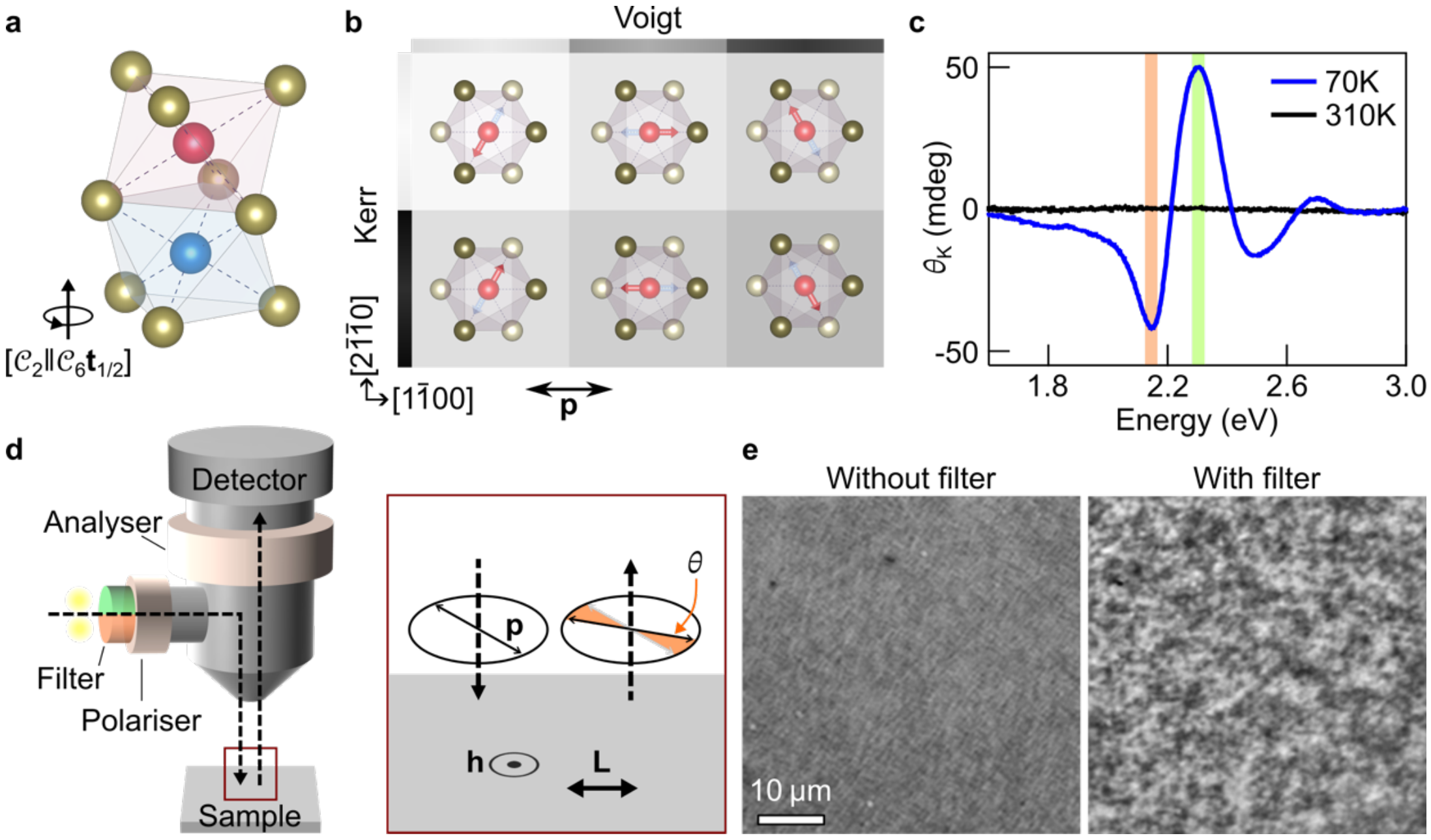

Figure 1: **a**, Unit cell of α-MnTe with Mn sublattices (red and blue) and Te atoms (yellow). **b**, Polar measurement geometry of the (0001)-plane for Mn spin configurations with **L** along $\langle 1\bar{1}00 \rangle$ easy axes and linear polarisation of the incident light, **p**, parallel to the $[1\bar{1}00]$ axis. The sign of **L** (and **h**) determines the polar Kerr contrast (rows), while the relative angle, $\mathbf{p} \angle \mathbf{L}$, determines the Voigt contrast (columns). Kerr and Voigt signals combine linearly to produce a total magneto-optical contrast intensity illustrated by the background greyscale tone of the six domain configurations. **c**, Kerr rotation spectrum measured on field-cooled $\langle 1\bar{1}00 \rangle$ easy-axis

gratings above (310 K) and below (70 K) the $T_N$. The coloured bands, centred on opposite spectrum peaks, indicate the wavelengths of light we use for our magneto-optical microscopy. **d**, Schematic of the microscope and polarisation rotation mechanism in the polar geometry. Light from a broad-spectrum LED lamp source passes through a split narrow-band wavelength filter and linear polariser, before illuminating the sample at normal incidence. Reflected light exhibits a magneto-optical rotation of the linear polarisation, $\theta = \theta_K + \theta_V$, where $\theta_K$ and $\theta_V$ are the Kerr and Voigt rotations, respectively. **e**, Wide-field differential intensity images of α-MnTe epilayer at 70 K using broadband (left) and narrow band illumination (right). Non-magnetic contrast has been removed by scaling to images taken above $T_N$ (see Methods).

## Wide-field magneto-optical imaging

The polar MOKE spectral dependence was measured on a single-domain state prepared by thermally cycling a patterned $\langle 1\bar{1}00 \rangle$ grating in a magnetic field applied along the MnTe out-of-plane c-axis (see Methods). The spectrum in Fig. 1c was measured in the remnant state at 310 K and 70 K, above and below $T_N$, respectively. At 310 K there is no detectable Kerr rotation, whereas at 70 K an energy-dependent Kerr angle of up to 50 mdeg is present. The sharp, alternating sign resonances, across a relatively narrow spectral window in the visible range, limits conventional wide-field Kerr microscopy of altermagnetic domains in α-MnTe using broadband white light illumination due to spectral self-cancellation of the integrated magneto-optical contrast. We overcome this spectral self-cancellation by pairing narrow-band illumination at the two opposite-sign extrema to generate a differential magnetic signal.

To image domains in real space, we employ wide-field polar magneto-optical microscopy (Fig. 1d).[36–39] Output from a broadband LED is time-division multiplexed through the two halves of a split narrow-bandpass filter centred at $\lambda$ = 540 nm and 578 nm (bandwidths of 15 nm and 21 nm, respectively). These bands coincide with opposite-sign extrema of the polar Kerr spectrum, capturing reversed magnetic contrast in sequential frames. Dividing each low-temperature image by its corresponding paramagnetic reference image taken above $T_N$ suppresses non-magnetic illumination and reflectivity backgrounds across the full field of view without needing a magnetically saturated reference. Although thermal normalisation does not eliminate non-magnetic temperature-dependent effects, such as differential thermal-contraction strain (which can itself modulate the magneto-optical response[40]), it cleanly isolates the magnetic domain contrast. Whereas broadband illumination yields negligible contrast across the 50 µm × 50 µm area of Fig. 1e (left) due to spectral self-cancellation, two-colour differential imaging at 540 nm and 578 nm reveals mixed-contrast domains (Fig. 1e, right) with micrometre-scale sizes consistent with previous PEEM measurements on identical films.[25]

## Separating Kerr and Voigt components

In Fig. 2, we show the controlled preparation of large single domains in patterned microstructures. The microstructures consist of 3 µm wide bars separated by 500 nm trenches arrayed to form gratings. Within a 250 µm wide field-of-view shown in Fig. 2, three patterned regions are visible, with gratings aligned to the 120º-separated symmetry equivalent $\langle 1\bar{1}00 \rangle$ axes. Lithographic patterning of this type has been shown to result in a magnetic anisotropy favouring alignment of domains parallel to the edges.[25] The fixing of **L**, along the principal $\langle 1\bar{1}00 \rangle$ axes, results in strong magneto-optical contrast in the gratings, compared to the unpatterned regions. In the zero-field-cooled (ZFC) state at 70 K (Fig. 2a), light and dark domains extend along the grating directions, superimposed on an intensity offset that depends on the grating orientation relative to the incident polarisation **p**. The approximately equal distribution of light/dark regions indicates that 180°-reversed **L** domains are aligned along the grating axes and carry opposite **h**.

Thermal cycling through $T_N$ with magnetic field applied along the [0001]-axis prepares the gratings into single domain states. The field-cooling polarity selects the sign of **h**, while the **L**-axis remains fixed by the grating orientation. After +80 mT field cooling, all three gratings show a uniform single-contrast response (Fig. 2b), with an orientation-dependent offset. Reversing the field-cooling polarity reverses **h** and shifts the contrast of all three gratings (Fig. 2c). Because **h**, and the Kerr response, are odd under reversal of the field-cooled state, while the **L**-axis and Voigt response are even, linear combinations of Figs. 2a–c separate the two symmetries. Figures 2d and 2e show the extracted Kerr component for the ZFC state and FC state, respectively. The contrast intensity is independent of grating orientation: in the ZFC state, the mixed population of domains with opposite **h** produces pronounced light/dark contrast within the gratings, and after field-cooling, this contrast becomes uniformly dark across all three gratings, indicating the selection of a single **h** domain state. Notably, the regions of high Kerr contrast, in both the ZFC and FC states, are confined to the patterned gratings, and in the unpatterned regions average towards mid-level grey. This is consistent with our previous XMCD-PEEM measurements, which resolved a distribution of mixed **h** domains in open space, with characteristic sizes which are comparable to the microscope resolution of ≈500nm.[25]

The extracted Voigt contrast (Fig. 2f) is uniform within each grating but varies in intensity with the grating orientation relative to **p**. This angular dependence reflects the **L**-axis in the measurement geometry and provides a signature of the Néel-vector axis. Together, the odd Kerr and even Voigt components resolve complementary aspects of the same altermagnetic order: its sign and its axis.

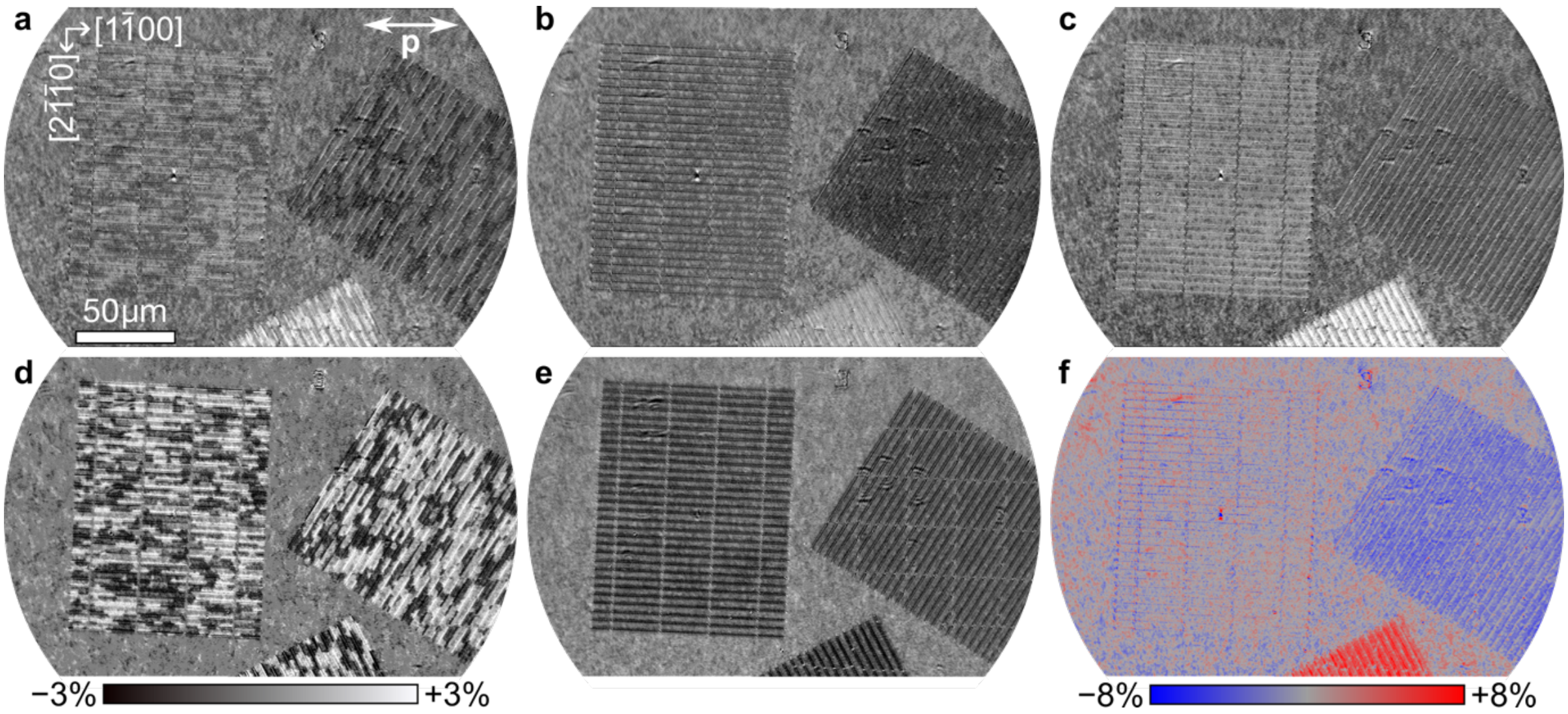

Figure 2: **a**, Wide-field differential contrast map of $\langle 1\bar{1}00 \rangle$ easy-axes grating microstructures, patterned in thin film α-MnTe, taken at 70 K. Gratings consist of 3 µm bars separated by 500 nm trenches. The **L**-axis aligns parallel to the grating edges which are symmetry allowed axes for **h**. Within each grating, time-reversed domains with opposite sign of **h**, appear as relative light/dark contrast. The angle of the gratings relative to the light linear polarisation, **p** (double-headed arrow), produces an additional contrast intensity offset. **b**, Thermal cycling in a +80mT field applied along the [0001]-direction prepares the gratings into a single **h** domain state. **c**, Opposite polarity (-80mT) field-cooling switches the single domain state. **d**, Kerr component of the ZFC state calculated through a combination of the images, 2**a** – (**b** + **c**). **e**, Kerr component of the FC state calculated from **b – c**. **f**, Constant Voigt component calculated from **b** + **c**.

## Temperature dependence of magneto-optical contrast

We explore the temperature dependence of the magneto-optical contrast (single-colour, 540 nm illumination) in a 40 µm × 20 µm grating aligned along $[1\bar{1}00]$ (Fig. 3). From 300 K to 235 K, no contrast is discernible and the pixel-intensity histogram has a single Gaussian peak. Sample drift prevented reliable measurements between 235 K and 187 K. At 180K, the onset of contrast appears, and the pixel intensity distribution broadens and forms a double-peak gaussian indicating the formation of domains with opposite Kerr signal. On cooling from 180 K to 50 K, the light/dark contrast increases and the two peaks separate further.

The two histogram peaks cannot be resolved from 300 K to 180 K. Below 180 K, the separation of the peaks increases approximately linearly down to 50 K, and the heating cycle follows the cooling cycle. The detection threshold at 180 K does not coincide with the Néel temperature, which is measured around 300 K in thin-film samples. A possible origin of this lower onset could be related to the temperature evolution of the electronic structure, which determines the magneto-optical response at 540 nm. Note that disappearance of the spontaneous AHE,[19] XMCD contrast,[25] and electronic band splitting[41] was observed at temperatures significantly below $T_N$ in epitaxial MnTe, while the sub-gap Kerr rotation in bulk MnTe persisted up to $T_N$.[27]

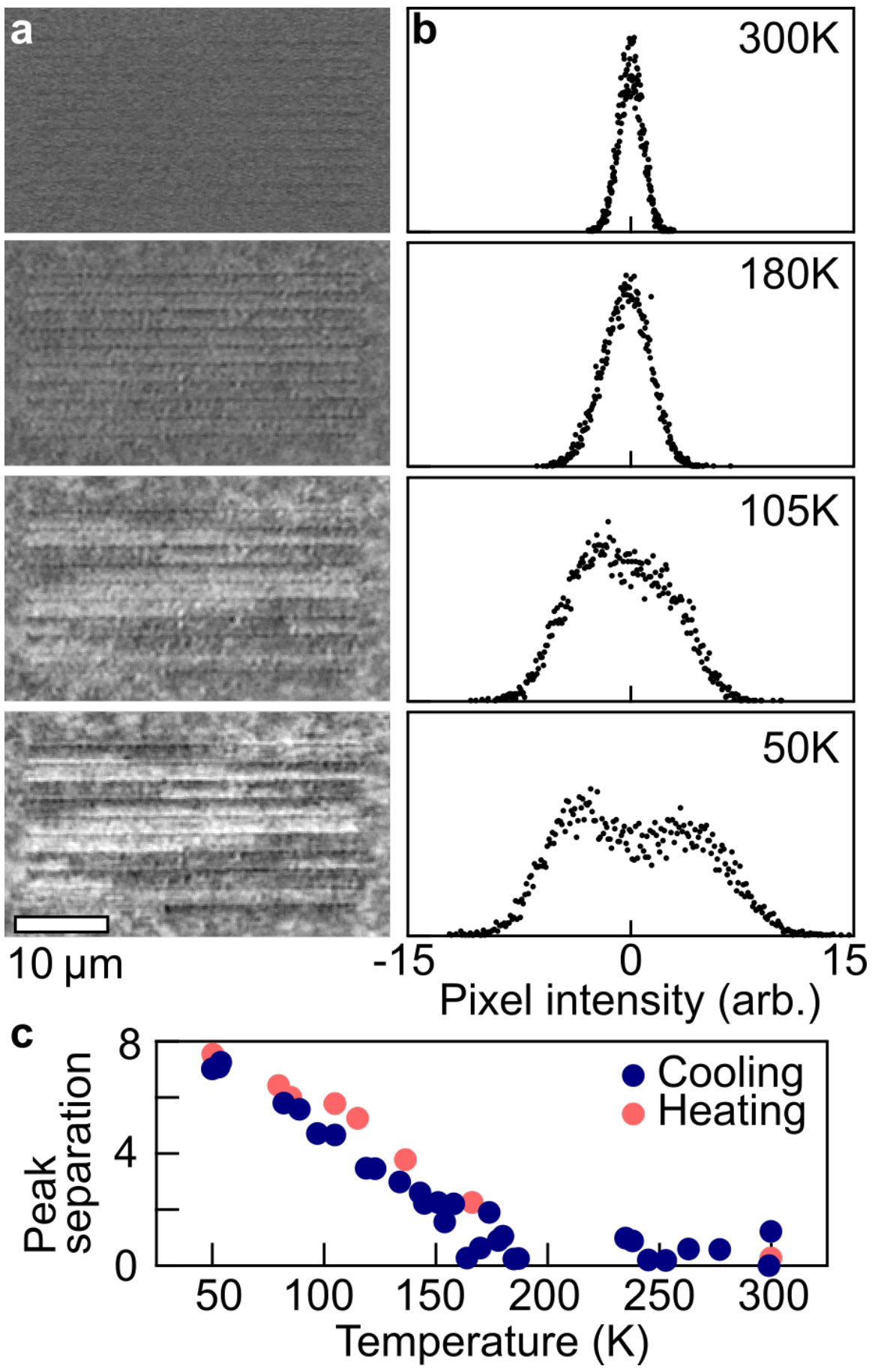

Figure 3: Temperature dependence of single-colour (540 nm) differential magneto-optical microscopy contrast in a $[1\bar{1}00]$ aligned α-MnTe thin-film grating, consisting of 2 µm bars separated by 150 nm trenches. **a**, Images show the appearance of light and dark magnetic contrast as the sample is cooled from 300 K to 50 K. **b**, Histogram distributions of the pixel intensity within the grating region show the onset of a double-peak gaussian, corresponding to mixed light/dark domains, below 180 K. **c**, The double-peak separation is plotted as a function of temperature and displays a linear increase as temperature is reduced below 180 K. This behaviour is consistent for cooling and heating cycles. Contrast is the difference between the image at each temperature and the 310 K reference image.

## Outlook

The wide-field two-colour magneto-optical imaging of altermagnetic domains demonstrated in this work establishes a powerful experimental technique for high-throughput characterisation of altermagnetic order at sub-micron length scales. It enables wide field-of-view capture of in-situ domain formation and switching in thin-film α-MnTe microstructures and devices, removing the need for slow point-by-point scanning, and provides sensitivity to both the axis and sign of the altermagnetic order parameter. This approach gives an accessible route for exploring the phenomenology of altermagnetic spintronics including real-time dynamics of domain nucleation and wall motion, which extends beyond the limitations of synchrotron-based and scanning probe imaging and can be made compatible with external stimuli.

# Methods

*Sample preparation*

The 50 nm α-MnTe epilayers studied in this work were grown at about 700 K by molecular beam epitaxy (MBE) on InP(111)A substrates. The MnTe grows with *c*-axis parallel to the substrate surface normal. To prevent surface oxidation of our MnTe films, we cap with 2 nm of aluminium. Microfabrication was carried out by spin-coating a 200 nm layer of polymethyl methacrylate (PMMA) photoresist then exposing the pattern by electron-beam lithography and developing in methyl isobutyl ketone (MIBK) mixed with isopropyl alcohol (IPA). Argon ion milling was used to fully etch the MnTe layer in the exposed areas and the photoresist was subsequently removed in acetone.

*Single domain MOKE spectroscopy*

The spectral dependence of the polar MOKE was measured using the rotating analyser technique. The experimental set-up consisted of an Energetiq LDLS white light source, collimating and focusing optics, two linear polarizers, and an Ocean Insight QE Pro spectrometer. The incident angle of light on the sample was less than 1º, measured from the normal to the surface of the sample.

The beam spot size was approximately 2 mm diameter. Therefore, to measure the polar MOKE spectrum integrated over a single **L** and **h** domain in our MnTe film, we patterned a 4 mm x 4 mm grating oriented along a $\langle 1\bar{1}00 \rangle$ direction with 2 µm bar width separated by 250 nm wide trenches. The microfabrication procedure follows the method as described above. Selection of a single domain type is achieved by field-cooling through the Néel temperature $T_{\mathrm{N}}$. The sample was initially heated up to 350 K, then an external magnetic field of 0.5 T was applied out-of-plane, parallel to the MnTe *c*-axis, and the sample was cooled to the target temperature of 70 K, at which point the external magnetic field was turned off. Spectroscopy measurements were conducted on the zero-field remnant state. This procedure was done for both polarity field-cools. The time-reversal-odd contribution to the magneto-optical response was extracted as,

$$\theta_{\mathrm{K}} = \frac{\theta(+0.5\mathrm{T}) - \theta(-0.5\mathrm{T})}{2}$$

where $\theta(\pm 0.5\mathrm{T})$ are the measured polarisation rotations after positive and negative field cooling.

### *Magneto-optical microscopy*

Magnetic domain observation was performed using a wide-field magneto-optical microscope equipped with broad-spectrum LED illumination and a 60×/0.7 long-working-distance objective lens, providing a spatial resolution of approximately 500 nm.[36–39] A split narrow-bandpass filter selected opposite extrema of the Kerr spectrum. Its two halves have transmission bands of 532.5–547.5 nm and 567.4–588.6 nm, each with >93% transmission. The microscope was configured in the polar geometry with perpendicular light incidence. For all imaging measurements, the analyser was positioned 5±0.5º away from the crossed-polariser configuration providing sensitivity to small rotations of the incident polarisation.

Differential imaging was performed using time-division multiplexed (synchronised dual-wavelength) illumination, with light alternately transmitted through each half of the split filter to acquire sequential two-colour frame pairs. Images were acquired in both wavelength bands at low temperature and in the paramagnetic state above $T_\mathrm{N}$. For each wavelength, the low-temperature image was normalised by the corresponding high-temperature reference image. The two ratio images were then subtracted. Because the magneto-optical response has opposite signs in the selected bands, this operation enhances the magnetic signal while suppressing common-mode variations in illumination, reflectivity and throughput. It does not require a magnetically saturated reference state and produces a wide-field differential contrast image. The resulting contrast is calculated as:

$$\frac{I_{\lambda_1}^{T<T_N}}{I_{\lambda_1}^{T>T_N}} - \frac{I_{\lambda_2}^{T<T_N}}{I_{\lambda_2}^{T>T_N}}$$

where $I_{\lambda}^{T<T_N}$ and $I_{\lambda}^{T>T_N}$ denote the low- and high-temperature images, respectively, acquired at wavelength $\lambda$. For single-channel images (Fig. 1e, left; Fig. 3) the contrast is the corresponding single-wavelength term, $I_{\lambda}^{T<T_N} - I_{\lambda}^{T>T_N}$.

For temperature-dependent measurements, the sample was mounted onto the cold finger of an optical flow cryostat and imaged during cooling from the paramagnetic state. A reference image was recorded at 310 K, above $T_\mathrm{N}$, and used to calculate the magneto-optical contrast at each temperature following the procedure described above. This allowed the emergence of magnetic domain contrast associated with the onset of altermagnetic order below $T_N$ to be tracked. Thermal sample drift induced by temperature changes was compensated using a piezo-driven stage.

## References

[1] Wadley, P., et al. Electrical switching of an antiferromagnet. Science 351.6273, 587-590 (2016). doi: 10.1126/science.aab1031.

[2] Jungwirth, T., Marti, X., Wadley, P. & Wunderlich, J. Antiferromagnetic spintronics. Nature Nanotechnology 11, 231–241 (2016). doi:10.1038/nnano.2016.18.

[3] Baltz, V. et al. Antiferromagnetic spintronics. Reviews of Modern Physics 90, 015005 (2018). doi:10.1103/RevModPhys.90.015005.

[4] Godinho, J. et al. Electrically induced and detected Néel vector reversal in a collinear antiferromagnet. Nature Communications 9, 4686 (2018). doi:10.1038/s41467-018-07092-2.

[5] Amin, O. J., Edmonds, K. W. & Wadley, P. Electrical control of antiferromagnets for the next generation of computing technology. Applied Physics Letters 117, 010501 (2020). doi:10.1063/5.0013917.

[6] Amin, O. J. et al. Antiferromagnetic half-skyrmions electrically generated and controlled at room temperature. Nature Nanotechnology 18, 849–853 (2023). doi:10.1038/s41565-023-01386-3.

[7] Amin, O. J. et al. Electrical control of 180° domain walls in an antiferromagnet. APL Materials 11, 091112 (2023). doi:10.1063/5.0156508.

[8] Šmejkal, L., Sinova, J. & Jungwirth, T. Beyond conventional ferromagnetism and antiferromagnetism: a phase with nonrelativistic spin and crystal rotation symmetry. Physical Review X 12, 031042 (2022). doi:10.1103/PhysRevX.12.031042.

[9] Šmejkal, L., Sinova, J. & Jungwirth, T. Emerging research landscape of altermagnetism. Physical Review X 12, 040501 (2022). doi:10.1103/PhysRevX.12.040501.

[10] Mazin, I. I. Altermagnetism in MnTe: origin, predicted manifestations, and routes to detwinning. Physical Review B 107, L100418 (2023). doi:10.1103/PhysRevB.107.L100418.

[11] González-Hernández, R. et al. Efficient electrical spin splitter based on nonrelativistic collinear antiferromagnetism. Physical Review Letters 126, 127701 (2021). doi:10.1103/PhysRevLett.126.127701.

[12] Jungwirth, T. et al. Altermagnetic spintronics. Nature Physics 22, 1012–1021 (2026). doi:10.1038/s41567-026-03337-w.

[13] Song, C. et al. Altermagnets as a new class of functional materials. Nature Reviews Materials 10, 473–485 (2025). doi:10.1038/s41578-025-00779-1.

[14] Šmejkal, L., González-Hernández, R., Jungwirth, T. & Sinova, J. Crystal time-reversal symmetry breaking and spontaneous Hall effect in collinear antiferromagnets. Science Advances 6, eaaz8809 (2020). doi:10.1126/sciadv.aaz8809.

[15] Krempaský, J. et al. Altermagnetic lifting of Kramers spin degeneracy. Nature 626, 517–522 (2024). doi:10.1038/s41586-023-06907-7.

[16] Lee, S. et al. Broken Kramers degeneracy in altermagnetic MnTe. Physical Review Letters 132, 036702 (2024). doi:10.1103/PhysRevLett.132.036702.

[17] Osumi, T. et al. Observation of a giant band splitting in altermagnetic MnTe. Physical Review B 109, 115102 (2024). doi:10.1103/PhysRevB.109.115102.

[18] Jungwirth, T. et al. Symmetry, microscopy and spectroscopy signatures of altermagnetism. Nature 649, 837–847 (2026). doi:10.1038/s41586-025-09883-2.

[19] Gonzalez Betancourt, R. D. et al. Spontaneous anomalous Hall effect arising from an unconventional compensated magnetic phase in a semiconductor. Physical Review Letters 130, 036702 (2023). doi:10.1103/PhysRevLett.130.036702.

[20] Kluczyk, K. P. et al. Coexistence of anomalous Hall effect and weak magnetization in a nominally collinear antiferromagnet MnTe. Physical Review B 110, 155201 (2024). doi:10.1103/PhysRevB.110.155201

[21] Hariki, A. et al. X-ray magnetic circular dichroism in altermagnetic α-MnTe. Physical Review Letters 132, 176701 (2024). doi:10.1103/PhysRevLett.132.176701.

[22] Hubert, M. et al. Anomalous spectroscopical effects in an antiferromagnetic semiconductor: the case of magneto-optical Kerr effect. physica status solidi (b) 262, 2400541 (2025). doi:10.1002/pssb.202400541.

[23] Gray, I. et al. Time-resolved magneto-optical effects in the altermagnet candidate MnTe. Applied Physics Letters 125, 212404 (2024). doi:10.1063/5.0244878.

[24] Yang, X. et al. Ultrafast magneto-optical fingerprints of altermagnetism in MnTe. Physical Review Letters 136, 256702 (2026). doi:10.1103/nyy3-h8wr.

[25] Amin, O. J. et al. Nanoscale imaging and control of altermagnetism in MnTe. Nature 636, 348–353 (2024). doi:10.1038/s41586-024-08234-x.

[26] Yamamoto, R. et al. Altermagnetic nanotextures revealed in bulk MnTe. Physical Review Applied 24, 034037 (2025). doi:10.1103/dp7v-qszq.

[27] Watanabe, G. et al. Magneto-optical imaging of macroscopic altermagnetic domains in MnTe. arXiv:2604.14947 (2026), preprint. doi:10.48550/arXiv.2604.14947.

[28] Liebman-Pelaez, A. et al. Strain continuously rotates the Néel vector in altermagnetic MnTe. arXiv:2604.07653 (2026).

[29] Yang, W. et al. Giant spontaneous Kerr effect and its self-doping dependence in altermagnetic MnTe. Sci. Adv. 12, eaei5386 (2026). doi:10.1126/sciadv.aei5386.

[30] Mead, B. F. et al. Spontaneous circular dichroism and memory effect from surface defects in altermagnetic MnTe. arXiv:2610.41797 (2026).

[31] Zhou, L.-J. et al. Imaging surface magnetization in altermagnetic MnTe films. arXiv:2605.25241 (2026).

[32] Galindez-Ruales, E. et al. Revealing the altermagnetism in hematite via XMCD imaging and anomalous Hall electrical transport. Advanced Materials 37, e05019 (2025). doi:10.1002/adma.202505019.

[33] Pan, H. et al. Experimental evidence of Néel-order-driven magneto-optical Kerr effect in an altermagnetic insulator. Physical Review Letters 136, 036701 (2026). doi:10.1103/q8ym-l2zt.

[34] Kriegner, D. et al. Magnetic anisotropy in antiferromagnetic hexagonal MnTe. Physical Review B 96, 214418 (2017). doi:10.1103/PhysRevB.96.214418.

[35] Ferré, J. & Gehring, G. A. Linear optical birefringence of magnetic crystals. Reports on Progress in Physics 47, 513–611 (1984). doi:10.1088/0034-4885/47/5/002.

[36] Soldatov, I. V. & Schäfer, R. Selective sensitivity in Kerr microscopy. Review of Scientific Instruments 88, 073701 (2017). doi:10.1063/1.4991820.

[37] Soldatov, I. V. & Schäfer, R. Advanced MOKE magnetometry in wide-field Kerr-microscopy. Journal of Applied Physics 122, 153906 (2017). doi:10.1063/1.5003719.

[38] Soldatov, I. V. & Schäfer, R. Advances in quantitative Kerr microscopy. Physical Review B 95, 014426 (2017). doi:10.1103/PhysRevB.95.014426.

[39] Schäfer, R., Oppeneer, P. M., Ognev, A. V., Samardak, A. S. & Soldatov, I. V. Analyzer-free, intensity-based, wide-field magneto-optical microscopy. Applied Physics Reviews 8, 031402 (2021). doi:10.1063/5.0051599.

[40] Sun, J., Du, Y. & Kan, E. Symmetry-breaking magneto-optical effects in altermagnets. Nano Letters 25, 14960–14966 (2025). doi:10.1021/acs.nanolett.5c03647.

[41] Hajlaoui, M. et al. Temperature dependence of relativistic valence band splitting induced by an altermagnetic phase transition. Advanced Materials 36, 2314076 (2024). doi:10.1002/adma.202314076.